\documentclass[fleqn,usenatbib]{mnras}

\usepackage{newtxtext,newtxmath}
\usepackage[T1]{fontenc}
\usepackage{microtype}
\usepackage{graphicx}
\usepackage{amsmath}
\usepackage{booktabs}
\usepackage{multirow}
\usepackage{enumitem}

\newcommand{\Euclid}{\textit{Euclid}}
\newcommand{\IE}{I_{\mathrm{E}}}
\newcommand{\YE}{Y_{\mathrm{E}}}
\newcommand{\JE}{J_{\mathrm{E}}}
\newcommand{\HE}{H_{\mathrm{E}}}
\newcommand{\asec}{^{\prime\prime}}
\newcommand{\amin}{^{\prime}}
\newcommand{\lrich}{\lambda_{500}}

\hypersetup{
  pdftitle={Strongly Lensed Images in Galaxy Clusters from Euclid DR1: A Gold Sample for High-Precision Lens Modelling},
  pdfsubject={Strong gravitational lensing in Euclid DR1-Foundation},
  pdfkeywords={gravitational lensing: strong -- galaxies: clusters: general -- surveys -- methods: observational -- catalogues}
}

\title[Strongly Lensed Images in Euclid DR1]{Strongly Lensed Images in Galaxy Clusters from \Euclid{} DR1: A~Gold~Sample for High-Precision Lens Modelling}

\author[X. Ma et al.]{
Xianghao Ma$^{1,2,3}$, Ran Li$^{3}$\thanks{Corresponding author. E-mail: \href{mailto:liran@bnu.edu.cn}{liran@bnu.edu.cn}}, Xiaoyue Cao$^{4}$, Yicheng Lai$^{1,2,3}$, Dingfeng Huang$^{3}$,
\newauthor
Zheng Fang$^{5}$, Xu Huang$^{4}$, Rui Li$^{4}$ and Yunlong Yin$^{1,2,3}$\\
$^{1}$National Astronomical Observatories, Chinese Academy of Sciences, 20A Datun Road, Chaoyang District, Beijing 100101, China\\
$^{2}$School of Astronomy and Space Science, University of Chinese Academy of Sciences, Beijing 100049, China\\
$^{3}$School of Physics and Astronomy, Beijing Normal University, Beijing 100875, China\\
$^{4}$Institute for Astrophysics, School of Physics, Zhengzhou University, Zhengzhou 450001, China\\
$^{5}$School of Physics and Astronomy, Sun Yat-sen University, DaXue Road 2, 519082, Zhuhai, People's Republic of China
}

\date{}
\pubyear{2026}

\begin{document}
\label{firstpage}
\pagerange{\pageref{firstpage}--\pageref{lastpage}}
\maketitle

\begin{abstract}
We present a catalogue of 1,051 strong gravitational lens candidates identified in a search of 33,101 galaxy cluster fields in \Euclid{} Data Release 1 (DR1), forming a gold sample for strong-lensing modelling. Based on the lensing morphology and the mass scale of the dominant deflector, we classify 451 candidates as galaxy-scale (Ga) lenses in cluster environments; the remaining 600 comprise 429 compact cluster-scale (cCL) and 171 extended cluster-scale (eCL) lenses. Of the full sample, 586 candidates (55.8\%) are potentially new discoveries in \Euclid{} imaging. To build the sample, we used general-purpose multimodal large language models (MLLMs) to search the fields of previously catalogued optical, X-ray and Sunyaev--Zel'dovich (SZ) clusters. The search proceeded in two stages: first, GPT-6.2-Sol scored each image cutout by direct inference; then, a team of GPT-6.2-Astra agents re-examined the high-scoring fields at native resolution to reject features that mimic strong lensing. Six human experts independently graded the retained fields, assigning Grade~A to 719 and Grade~B to 332 of them. Among the \Euclid{} Q1 strong-lensing clusters in our search fields, we recover 26 of the 31 systems with lensing probability $\mathcal{P}_{\mathrm{lens}} \geq 0.8$ (83.9\%), and all 14 secure systems ($\mathcal{P}_{\mathrm{lens}} = 1$) are recovered as Grade~A. These recovery rates indicate a high completeness for clusters hosting high-quality lensed images. The catalogue provides a large sample for cluster mass modelling and for studies of gravitationally magnified high-redshift galaxies.
\end{abstract}


\section{Introduction}
\label{sec:intro}

Strong gravitational lensing by galaxy clusters provides a uniquely direct probe of the total (dark plus baryonic) matter distribution in the cores of the most massive bound structures in the Universe \citep[e.g.,][]{kneib2011,grillo2015,bergamini2023}. Multiply imaged background galaxies and giant tangential arcs tightly constrain inner dark-matter halo profiles, the abundance and compactness of cluster-member subhaloes, and cosmic geometry through strong-lensing distance ratios across multiple source planes \citep[e.g.,][]{sharon2020}. Simultaneously, cluster gravitational telescopes magnify faint, high-redshift star-forming galaxies by factors of several to tens, bringing intrinsically low-luminosity populations at $z > 6$ within reach of imaging and spectroscopy \citep[e.g.,][]{atek2025}.

Because strong-lensing galaxy clusters are intrinsically rare---requiring both high projected mass density and a favourable alignment of background sources \citep{oguri2009}---building statistically powerful samples has historically been limited by the trade-off between sky area and angular resolution. Ground-based wide-field surveys such as the Dark Energy Survey (DES), the Hyper Suprime-Cam Subaru Strategic Program (HSC-SSP), and the DESI Legacy Imaging Surveys have dramatically expanded candidate lists across thousands of square degrees \citep[e.g.,][]{jacobs2019,huang2020,jaelani2020,rojas2022,zhang2026}, yet seeing-limited resolution ($\mathrm{FWHM} \gtrsim 0.7\asec$--$1.2\asec$) blends compact arcs into the light of foreground galaxies and makes thin arcs difficult to distinguish from edge-on discs or tidal features. Wide-area X-ray surveys such as the Massive Cluster Survey (MACS) identify massive clusters for follow-up \citep{ebeling2001}. Targeted observations with the \textit{Hubble Space Telescope}, such as those of clusters from the Sloan Giant Arcs Survey \citep{sharon2020}, provide high angular resolution over small fields of view.

The ESA \Euclid{} mission \citep{mellier2025} breaks this trade-off by combining space-based optical resolution in the broad $\IE$ band from the Visible Instrument (VIS; $0.1\asec$ pixels, $\mathrm{FWHM} \approx 0.13\asec$; \citealt{cropper2025}) with near-infrared $\YE$, $\JE$, and $\HE$ imaging from the Near-Infrared Spectrometer and Photometer (NISP; \citealt{jahnke2025}) over an eventual $\sim 14\,000\,\mathrm{deg}^2$ Euclid Wide Survey \citep{scaramella2022}. The power of \Euclid{} for cluster strong lensing was demonstrated in Early Release Observations of Abell~2390 and Abell~2764 \citep{atek2025} and quantified systematically in the Quick Data Release~1 (Q1; $63.1\,\mathrm{deg}^2$) by \citet{bergamini}, who visually inspected 1,260 cluster fields and identified 83 strong-lensing clusters with lensing probability $\mathcal{P}_{\mathrm{lens}} > 0.5$---predicting more than 4,500 strong-lensing clusters across the full mission.

Scaling cluster-centred inspection from Q1 ($\sim 10^3$ fields) to DR1-Foundation ($\sim 3\times 10^4$ fields; \citealt{dr1}) is prohibitive for purely human visual inspection. Examining tens of thousands of crowded cluster cores---each requiring careful zoom-in examination of faint blue and red structures embedded in bright intracluster and galaxy light---is extremely labour-intensive and difficult to audit reproducibly. Downstream spectroscopic follow-up and lens modelling also benefit from explicit candidate positions and interpretable morphological descriptions so that observers can directly inspect the proposed features and test alternative non-lensing explanations.

Automated machine-learning pipelines offer a natural route beyond purely visual inspection, yet supervised detectors remain sensitive to training-set realism and coverage. For instance, \citet{bazzanini2026} used a Mask R-CNN to detect gravitational arcs in \Euclid{} cluster images. On simulated test images, the network achieved a precision of 75.9\% and a recall of 58.0\%. When evaluated against all visually identified arcs in 20 Q1 clusters, these values fell to 19\% and 42\%, respectively. The authors identified differences between simulated and observed images and the limited representation of small, faint arcs in the training set as likely contributors.

These challenges motivated us to explore general-purpose multimodal large language models (MLLMs), specifically GPT-6.2-Sol and GPT-6.2-Astra, for strong-lens searches in galaxy cluster fields. We specified the morphological criteria in natural-language prompts and applied the models directly to DR1 images without assembling a dedicated labelled training set or fine-tuning them. For each proposed lensing feature, the MLLM returns an approximate position, a score and a brief description of the visible morphological evidence.

The paper is organised as follows. Section~\ref{sec:data} describes the parent cluster sample and \Euclid{} DR1 imaging. Section~\ref{sec:screening} details the two-stage MLLM screening pipeline, expert visual inspection and lens-scale classification. Section~\ref{sec:results} presents the multi-scale lens catalogue and the redshift and richness distributions of the parent clusters. Section~\ref{sec:discussion} discusses the limitations of MLLM screening and evaluates the purity and completeness of our catalogue, including a comparison with \Euclid{} Q1. Section~\ref{sec:conclusions} summarises our conclusions.

\section{Parent cluster sample and \Euclid{} DR1 imaging}
\label{sec:data}

\subsection{Cluster sample selection}
\label{sec:parent}

We adapted the \Euclid{} Q1 cluster selection method of \citet{bergamini} to construct a parent sample from 23 public catalogues (Table~\ref{tab:parent_catalogues}). Of the 200,992 entries from the \citet[][hereafter WH24]{wh24} cluster catalogue in the adopted DR1 merged-catalogue (MER) VIS footprints, we selected 25,073 clusters with optical richness $\lambda_{500}>30$. We also used the DESI Legacy Imaging Surveys DR8 group catalogue of \citet{yang2021} and 21 supplementary optical, X-ray and Sunyaev--Zel'dovich (SZ) catalogues.

We cross-matched and merged entries from these 21 catalogues within the DR1 MER VIS footprints using a $30\asec$ matching radius about each adopted centre, giving priority to brightest cluster galaxy (BCG) or optical positions. Of the 18,176 deduplicated systems, we retained 7,990 for which none of the constituent catalogue entries lay within $30\asec$ of any entry in the full WH24 catalogue, irrespective of richness.

Giving priority to WH24 centres in the $30\asec$ cross-matching merged 34 close pairs. For Yang DESI DR8, we selected systems with $\log_{10}[M_{\mathrm{h}}/(h^{-1}\mathrm{M}_{\odot})]\geq14.24$ (chosen as an approximate counterpart to the WH24 richness threshold of $\lambda_{500}=30$). Deduplicating these centres within a $30\asec$ radius yielded 3,792 fields. Of the 36,821 selected centres, 3,607 lacked finite, non-zero science pixels near the centre. We archived 33,214 cutouts and excluded 113 with only $\YE$-band imaging, leaving 33,101 fields for screening.

\begin{figure}
\centering
\includegraphics[width=\columnwidth]{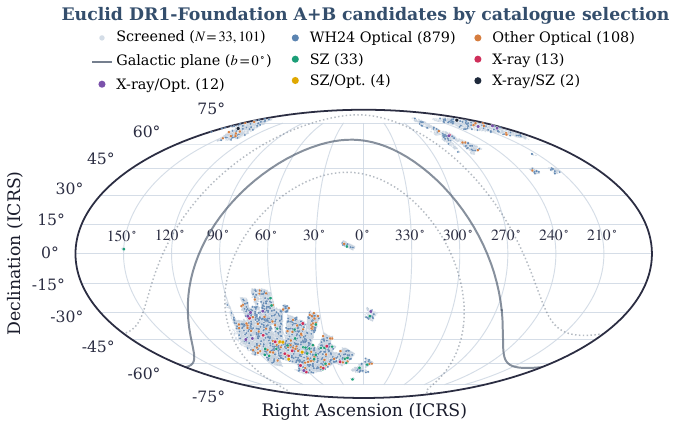}
\caption{Equatorial distribution of the 33,101 screened fields and the 1,051 Grade~A and Grade~B strong-lens candidates. Colour indicates the selection waveband of the representative parent cluster catalogue (Table~\ref{tab:parent_catalogues}): WH24 optical (879), other optical catalogues (108), SZ (33), X-ray (13), X-ray/optical (12), SZ/optical (4) and X-ray/SZ (2). Other screened fields appear in light grey. Curves mark the Galactic plane ($b=0^\circ$) and $|b|=20^\circ$.}
\label{fig:sky_sample}
\end{figure}

Figure~\ref{fig:sky_sample} displays the all-sky equatorial distribution of the 33,101 screened fields across the \Euclid{} DR1-Foundation wide and deep footprints, cleanly avoiding the Galactic plane ($|b| \lesssim 20^\circ$), together with the 1,051 Grade~A and Grade~B strong-lens candidates identified in Sections~\ref{sec:screening} and~\ref{sec:results}, coloured by parent-catalogue selection waveband (Table~\ref{tab:parent_catalogues}). While WH24 optical clusters span the entire footprint (879 candidates), the supplementary optical, SZ, X-ray and multi-wavelength catalogues contribute 172 additional candidates across their respective survey regions. Among the 32,184 screened fields with available parent catalogue redshifts, clusters span $0.004 \leq z \leq 1.95$ with a median redshift of $z_{\mathrm{med}} = 0.586$ (16th--84th percentiles: $0.30$--$0.89$). The WH24 subset spans $30 < \lrich \leq 373.8$ with median richness $38.3$ and 90th percentile $62.2$.

\subsection{Adaptive cutouts and false-colour composites}
\label{sec:display}

Galaxy clusters span a wide range of angular sizes, making it difficult to adopt a single cutout size that adequately captures the central regions of all clusters. Starting from a field centred on the catalogue position, typically $3\amin\times3\amin$, we used GPT-6.2-Sol to determine the cutout dimensions adaptively. The model visually assessed the spatial extent of the central galaxy or cluster core and its immediate surroundings, retaining nearby structures relevant to strong-lensing identification while excluding unrelated peripheral structures. The width and height of each rectangular cutout were determined independently, with the centre fixed at the catalogue position. We extracted each cutout at the native VIS pixel scale of $0.1\asec$ per pixel. The MLLM prompts used for adaptive cutout selection, initial screening and multi-agent reassessment are provided in the accompanying public data release (see Data Availability).

The resulting cutouts have median dimensions of $66\asec\times63\asec$, with 90.7\% fully enclosing a circular region of radius $20\asec$ around the catalogue centre. To assess whether adaptive cropping could exclude lensing features, we compared the cutout boundaries with 18 reference features that we identified in published \Euclid{} Q1 images of 10 high-confidence strong-lensing clusters \citep{bergamini}. The initial screening cutouts covered all 18 reference features. These results suggest that our adaptive cropping strategy preserves the central strong-lensing regions of the clusters examined.

We registered the $\HE$, $\YE$ and VIS images to the VIS pixel grid and mapped them to the red, green and blue channels, respectively, spanning the optical-to-near-infrared wavelength baseline while omitting the intermediate $\JE$ band. After subtracting the sky background in each band and applying fixed linear gains, we stretched all three channels with a common nonlinear midtones transfer function (MTF). We determined the black point, white point and midtones parameter adaptively for each field. To improve the effective angular resolution of the colour composite, we replaced its CIELAB lightness component ($L^*$) with the lightness of the higher-resolution VIS image after matching the two lightness distributions. Fields with only VIS imaging were displayed in greyscale.

\begin{figure*}
\centering
\includegraphics[width=0.9789\textwidth]{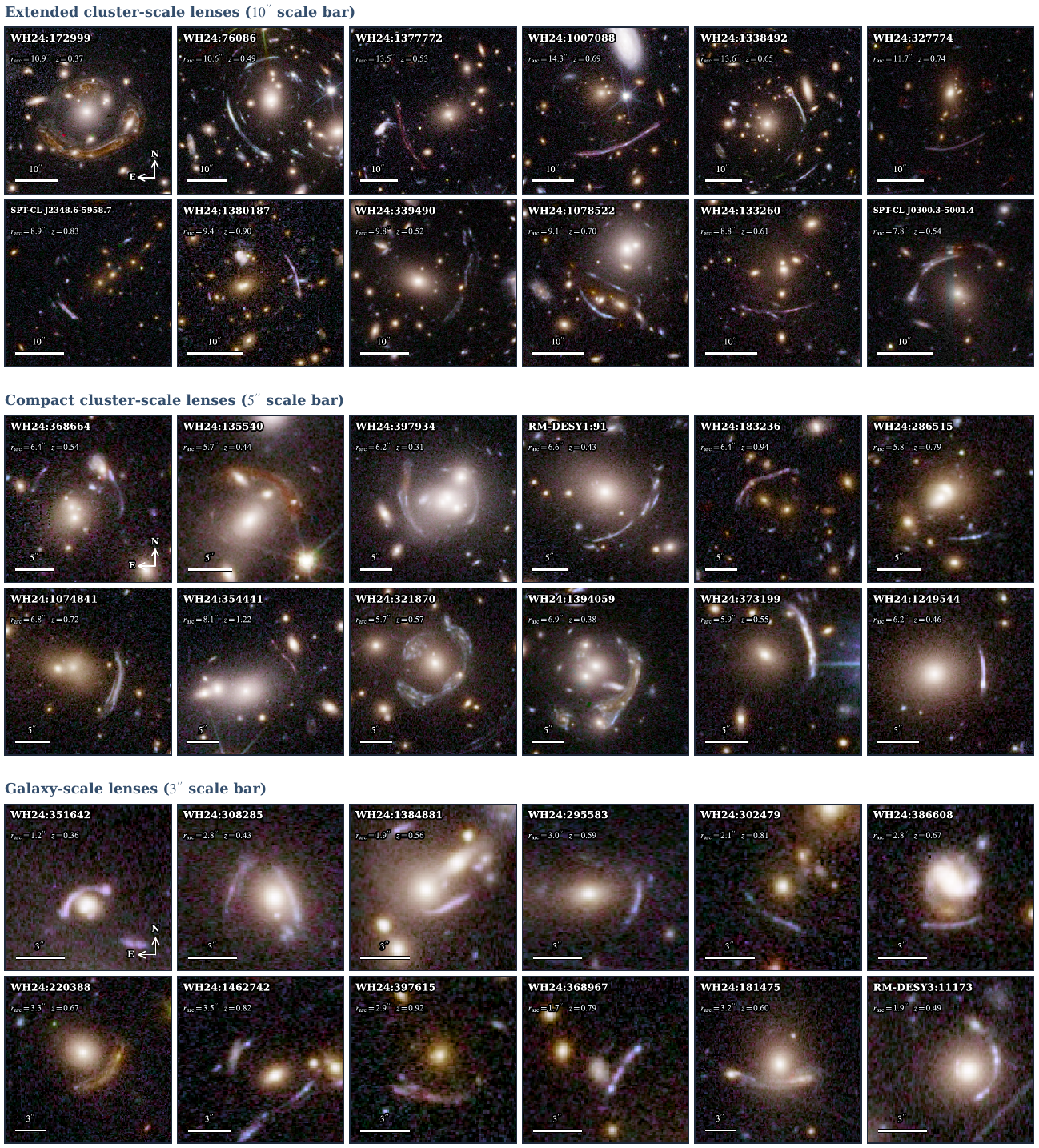}
\caption{Thirty-six Grade~A strong-lens candidates potentially newly identified in \Euclid{} imaging. None has a secure counterpart in the previous \Euclid{} lens searches listed in Table~\ref{tab:lens_matches}. The \Euclid{} DR1 $\HE/\YE/\mathrm{VIS}$ images (north up, east left) are grouped into 12 extended cluster-scale systems (top two rows, $10\asec$ scale bar), 12 compact cluster-scale systems (third and fourth rows, $5\asec$ scale bar), and 12 galaxy-scale systems (bottom two rows, $3\asec$ scale bar). Each panel gives the parent catalogue ID, $r_{\mathrm{arc}}$ and parent cluster redshift.}
\label{fig:gallery}
\end{figure*}

Figure~\ref{fig:gallery} illustrates the resulting $\HE/\YE/\mathrm{VIS}$ colour composites across angular scales using 36 Grade~A candidates from our final catalogue (Sections~\ref{sec:screening} and~\ref{sec:results}), showing how the native VIS resolution preserves thin tangential arcs and compact Einstein rings from cluster cores down to individual galaxies.

\section{MLLM search pipeline and classification}
\label{sec:screening}

\subsection{Initial screening by direct MLLM inference}
\label{sec:initial_screening}

We submitted one Responses API request per cutout and used the Batch API to process the 33,101 requests asynchronously in 288 batches. Processing these cutouts took approximately one hour.

Each request supplied GPT-6.2-Sol with one anonymous PNG cutout (\texttt{standard} reasoning mode, \texttt{high} reasoning effort, \texttt{original} image detail, \texttt{store=false}).

For each cutout, GPT-6.2-Sol returns a structured output listing up to five candidate features ranked by estimated lensing probability, along with each candidate's approximate image coordinates, provisional scale (galaxy, cluster or uncertain) and a brief description (up to 100 words) of the visible morphological evidence. The model also provides a field summary and adopts the highest candidate probability as the field score $S$.

In preliminary tests, the model often mistook three types of features for signs of strong lensing. We therefore explicitly instructed the model to check for (i) edge-on disc galaxies, (ii) spiral arms, rings and tidal tails, and (iii) chance alignments of compact sources.

We screened 33,101 cutouts, comprising 31,985 $\HE/\YE/\mathrm{VIS}$ colour images and 1,116 VIS-only images. Total API consumption was $74.07\times 10^6$ tokens ($37.30\times 10^6$ input, $36.76\times 10^6$ output including $28.71\times 10^6$ reasoning tokens).

\begin{figure}
\centering
\includegraphics[width=\columnwidth]{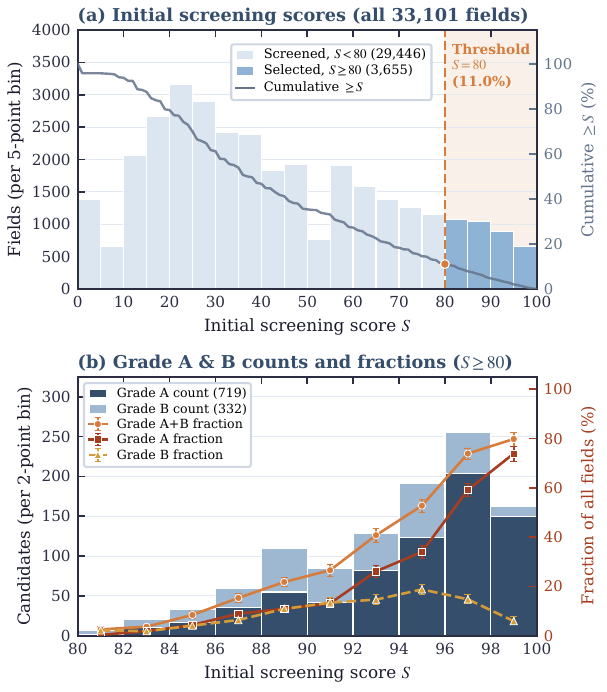}
\caption{GPT-6.2-Sol initial screening score $S$ distribution and candidate counts and fractions. (a)~Score histogram across all 33,101 screened cutouts in 5-point bins, with the vertical dashed line and shaded region marking the $S \geq 80$ selection threshold (3,655 fields, 11.0\%) and the solid curve (right axis) showing the cumulative fraction with score $\geq S$. (b)~Stacked counts of Grade~A (719; dark blue) and Grade~B (332; light blue) candidates in 2-point bins across $80 \leq S \leq 100$ (left axis). The curves give the fractions of screened cutouts in each score bin retained as Grade~A+B, A and B candidates (right axis, 68\% Wilson intervals).}
\label{fig:firstpass_scores}
\end{figure}

We set the field selection threshold to 80 on the 0--100 scale (Fig.~\ref{fig:firstpass_scores}a). The criterion $S \geq 80$ selects 3,655 fields (11.0\%), comprising 3,577 colour and 78 VIS-only cutouts. The selected fields contain 7,141 candidate lens features.

The $30\asec$ radius used to group catalogue centres was smaller than the typical cutout dimensions, so neighbouring fields could contain duplicate detections. We converted all 7,141 candidate positions from the initial screening to sky coordinates and merged two fields if any pair of candidates, one from each field, lay within $1\asec$ of each other. This positional deduplication reduced the sample from 3,655 to 3,419 distinct fields.

\subsection{Agent-based morphological reassessment}
\label{sec:agent_review}

In the initial screening, each Responses API request contained only a single image of the full field. With this fixed view, GPT-6.2-Sol could miss faint arcs or mistake disc galaxies or chance alignments of galaxies for signs of strong lensing. We therefore used a team of agents powered by GPT-6.2-Astra in Codex to reassess the selected fields. The agents could autonomously recrop and zoom in on local regions, adjusting the centre, size and intensity scaling of each cutout to examine faint structures in relation to nearby galaxies.

Rather than relying on a single subagent, we deployed a four-agent team consisting of one lead agent and three independent subagents. The three subagents followed identical inspection criteria and search protocols, but examined the fields in different orders. This design is motivated by how an MLLM operates in an agentic workflow: rather than evaluating each field in isolation, it inspects multiple fields sequentially within a continuous context. Varying the inspection order across the three subagents ensures that every field is assessed at different points in the sequence and after different preceding fields, thereby mitigating both context contamination from previously examined fields and position-dependent lapses in attention. At the same time, obtaining three independent assessments under the same criteria helps suppress the inherent stochasticity of MLLM outputs, reducing both missed detections and stochastic false positives.

\begin{figure}
\centering
\includegraphics[width=\columnwidth]{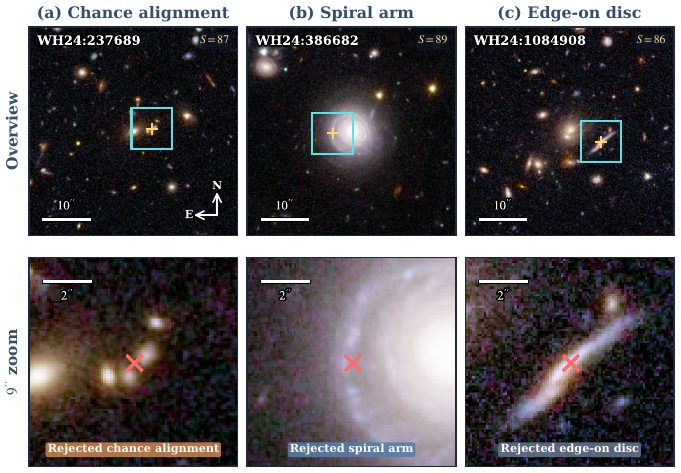}
\caption{Three representative classes of non-lens impostors rejected during morphological reassessment: (a)~chance alignment (WH24:237689), (b)~spiral arm (WH24:386682) and (c)~edge-on disc (WH24:1084908). \textbf{Top row:} $\HE/\YE/\mathrm{VIS}$ overview with all initial-screening proposals (yellow crosses) and the $9\asec \times 9\asec$ local zoom box (cyan square). \textbf{Bottom row:} $9\asec$ native-pixel crop showing the rejected initial-screening mark (red cross). North is up and east is left.}
\label{fig:morphology}
\end{figure}

Specifically, when inspecting a given field, each subagent independently searched the unmarked field for lensed arcs or multiple images before revisiting all candidates reported during the initial screening. Using native-pixel local cutouts, the subagents tested each candidate against common non-lensing explanations, checking whether an apparent arc resolved into separate compact sources, wound continuously into the disc of a host galaxy, showed the bulge-and-disc morphology of an edge-on galaxy or connected to nearby galaxies through tidal tails or bridges. Figure~\ref{fig:morphology} illustrates three common types of false positives identified during the initial screening and rejected during the morphological reassessment:
\begin{itemize}[leftmargin=1.2em,itemsep=2pt,topsep=3pt]
\item \textit{Chance alignment (WH24:237689, $S=87$).} Several compact sources follow a curved arrangement that resembles a gravitationally lensed arc at first glance. Inspection at the native pixel scale reveals distinct sources with different sizes and surface-brightness profiles, with no continuous emission connecting them.
\item \textit{Spiral arm (WH24:386682, $S=89$).} The curved blue ridge winds smoothly into the host disc of a face-on galaxy rather than forming an independent lensed arc.
\item \textit{Edge-on disc (WH24:1084908, $S=86$).} The native-pixel colour cutout reveals a warm central bulge with symmetric, tapering disc wings along a single axis.
\end{itemize}

After the three subagents completed their inspections, the lead agent checked the position and shape of each marked feature in the full field and in local cutouts. When assessments differed, the lead agent judged each candidate on its morphology; even a feature reported by only one subagent could be retained if the images supported a lensing interpretation. The lead agent classified each retained feature as \textit{credible} or \textit{pending} based on the strength of the morphological evidence. Features exhibiting clear lensing signatures, such as tangentially curved arcs around a plausible deflector, were classified as \textit{credible}, whereas features for which a lensing interpretation remained plausible but could not be reliably distinguished from alternative explanations were classified as \textit{pending} and flagged for further visual inspection. For every retained field, the agent team recorded each candidate arc as a pixel polyline along its ridge (or as point coordinates for compact multiple images) in the representative cutout (\texttt{regions.csv}; Appendix~\ref{sec:format}). Of the 3,419 fields that underwent morphological reassessment, 1,335 (39.0\%) were retained for the final expert-inspection sample.

\subsection{Visual inspection by strong-lensing experts}
\label{sec:expert_inspection}

Six human strong-lensing experts independently inspected each of the 1,335 fields in the final analysis sample. Following \citet{bergamini}, each expert classified a field as A (lens, weight 1), B (uncertain, weight 0.5) or C (non-lens, weight 0), and we computed the lensing probability $\mathcal{P}_{\mathrm{lens}} = (N_{\mathrm{A}} + 0.5 N_{\mathrm{B}}) / (N_{\mathrm{A}} + N_{\mathrm{B}} + N_{\mathrm{C}})$ from the counts of A, B and C votes. We assigned Grade~A for $\mathcal{P}_{\mathrm{lens}} \geq 0.8$, Grade~B for $0.5 \leq \mathcal{P}_{\mathrm{lens}} < 0.8$ and Grade~C for $\mathcal{P}_{\mathrm{lens}} < 0.5$.

\subsection{Lens-scale classification}
\label{sec:lens_scale}

Strong-lensing systems at different scales require distinct modelling approaches, ranging from single-deflector models for galaxy-scale lenses to multi-component halo and member-galaxy models for cluster-scale systems. Moreover, within our cluster-selected sample, many non-galaxy-scale lenses do not display the wide-separation arcs spanning an extended cluster core typical of classical cluster lenses; instead, their arcs are confined to a compact region around a dominant BCG and its close companions, or a local concentration of a few neighbouring galaxies, and therefore involve more localised mass distributions in lens modelling. To capture this distinction alongside the modelling requirements, we divided the cluster-scale lenses into two classes and classified the primary lens system in each of the 1,051 Grade~A and Grade~B candidate fields directly from the imaging into three apparent scales---galaxy (Ga), compact cluster (cCL) or extended cluster (eCL). The classification combined two complementary criteria: a \textit{radius-based} criterion derived from the characteristic arc radius $r_{\mathrm{arc}}$, and a \textit{morphology-based} criterion based on the lensing configuration and surrounding galaxy distribution.

\textit{Radius-based criterion.} During morphological reassessment (Section~\ref{sec:agent_review}), the agents estimated a reference lens centre for each candidate arc or multiple-image configuration by examining the curvature and spatial distribution of the lensing features relative to the foreground galaxies. When the lensing features encircled a single galaxy, the centre was generally associated with the apparent centre of that deflector; for more complex multi-galaxy configurations, the agents considered the relative positions of the arcs, candidate counter-images and nearby bright galaxies to identify a plausible common lens centre. For each traced arc polyline, we computed the median angular separation of its vertices from this adopted lens centre, and for multi-arc systems we took the equal-weighted median across individual arcs to obtain the characteristic arc radius $r_{\mathrm{arc}}$. Applying reference boundaries at $3\asec$ and $8\asec$ then yields an initial radius-based classification into Ga ($r_{\mathrm{arc}} < 3\asec$), cCL ($3\asec \leq r_{\mathrm{arc}} < 8\asec$) or eCL ($r_{\mathrm{arc}} \geq 8\asec$).

\textit{Morphology-based criterion.} Alongside the arc radius, we examined each candidate visually at two spatial scales: local cutouts to identify which foreground galaxy or galaxies are encircled by the arcs and candidate counter-images, and the full cutout to evaluate the extent of the surrounding galaxy distribution. On this basis, we defined three morphological scale classes:
\begin{enumerate}[leftmargin=1.4em,itemsep=3pt,topsep=3pt]
\item \textit{Galaxy scale (Ga).} An arc or partial ring closely encircles a single identifiable galaxy, with any counter-images arranged about the same centre, so that the lensing morphology appears dominated by a single deflector. The deflector may be a BCG or an individual cluster member within a crowded field, with the lensed features remaining tightly confined to that single galaxy.
\item \textit{Compact cluster scale (cCL).} The arcs surround a bright galaxy together with its close companions, or span several neighbouring galaxies of comparable brightness within a mainly local, possibly multi-peaked concentration.
\item \textit{Extended cluster scale (eCL).} The arcs trace a cluster core---often passing between several bright galaxies or appearing on different sides of the core---within a galaxy concentration extending well beyond the arc region, centred either on a prominent brightest cluster galaxy or on multiple bright concentrations.
\end{enumerate}

\textit{Combining the two criteria.} When the radius-based and morphology-based classifications agreed, we adopted that class; when they disagreed, we prioritised the morphology-based classification (for example, assigning arcs with $r_{\mathrm{arc}}$ slightly below $3\asec$ that jointly enclose several bright galaxies to cCL). If the morphological evidence was inconclusive, we retained the radius-based classification. For the two catalogue systems comprising point-like multiple images only, where $r_{\mathrm{arc}}$ is not measured, we assigned the scale solely from the morphology-based criterion. Because our parent sample targets galaxy cluster fields, we do not attempt a quantitative environmental sub-classification for the galaxy-scale systems.

\section{Results}
\label{sec:results}

\subsection{Strong-lens candidate catalogue}
\label{sec:catalogue_properties}

Across the 33,101 screened fields, we identified 1,051 strong-lens candidates---719 Grade~A and 332 Grade~B, counting one primary system per field---corresponding to an overall candidate fraction of 3.2\% and an expert-confirmed purity of 78.7\% among the 1,335 reviewed fields in the analysis, while the remaining 284 fields were classified as Grade~C and excluded from the catalogue. Of the Grade~A candidates, 474 (65.9\%) received unanimous lens votes ($\mathcal{P}_{\mathrm{lens}} = 1$).

Of the 1,051 strong-lens candidates identified in this work, 1,000 (95.1\%) have no archival HST or JWST imaging covering their lensing configurations. By combining high angular resolution with wide sky coverage, \Euclid{} enables a detailed characterisation of these systems on a scale previously difficult to achieve with space-based observations.

We cross-matched our sample with existing strong-lensing catalogues and published lens searches (Table~\ref{tab:lens_matches}). For 445 candidates (42.3\%), we found no secure counterparts in the catalogues and literature examined. These potentially new candidates comprise 96 extended cluster-scale, 207 compact cluster-scale and 142 galaxy-scale systems, including 231 Grade~A and 214 Grade~B candidates.

The remaining 606 candidates (57.7\%) have counterparts in previous studies, including 465 reported by other \Euclid{} searches and 277 by non-\Euclid{} searches, with 136 appearing in both.

Figure~\ref{fig:firstpass_scores}b shows the fraction of screened cutouts in each score bin retained as Grade~A or B candidates. This fraction increases monotonically from 2.5\% (7/275) at $80 \leq S < 82$ to 79.8\% (162/203) at $S \geq 98$. The Grade~B fraction peaks at 18.8\% at $94 \leq S < 96$ and falls to 5.9\% in the highest bin, where 150 of the 162 candidates are Grade~A.

Figure~\ref{fig:sky_sample} shows the sky distribution of the catalogue by parent-catalogue selection waveband and Fig.~\ref{fig:gallery} illustrates representative Grade~A systems across angular scales. Nearly all candidates have multi-band $\HE/\YE/\mathrm{VIS}$ colour imaging (1,026 fields), with the remaining 25 relying on VIS alone. The accompanying machine-readable table (\texttt{candidates\_AB.csv}; Appendix~\ref{sec:format}) lists all Grade~A and Grade~B candidates together with their lensing probabilities $\mathcal{P}_{\mathrm{lens}}$ and grades, as well as the adopted lens coordinates, primary lens scales and measured arc radii for the Grade~A and Grade~B candidates.

\subsection{Lens-scale distribution}
\label{sec:morph_results}

\begin{figure}
\centering
\includegraphics[width=\columnwidth]{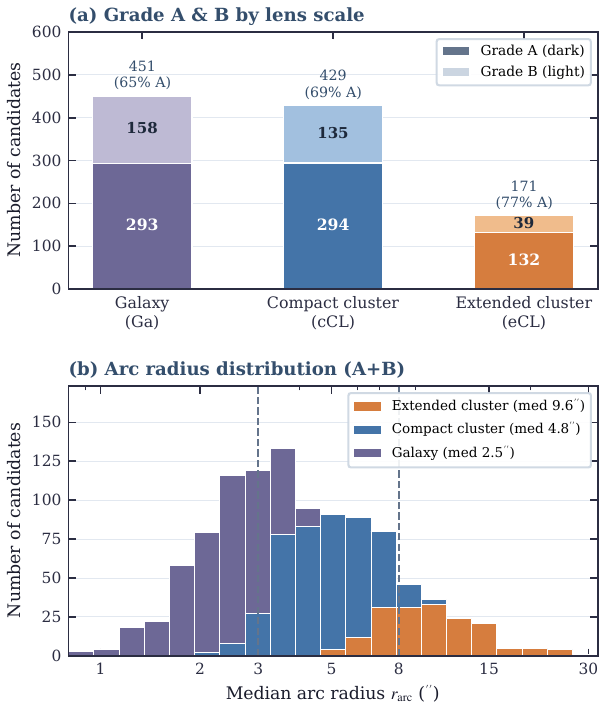}
\caption{Properties of the 1,051 Grade~A and Grade~B strong-lens candidates. (a)~Counts of Grade~A (dark) and Grade~B (light) candidates by primary lens scale, annotated with total counts and the Grade~A percentage in each class. (b)~Distribution of median arc radius $r_{\mathrm{arc}}$ across the 1,049 Grade~A+B systems with traced arcs, stacked by lens scale; vertical dashed lines indicate the $3\asec$ and $8\asec$ initial scale guides.}
\label{fig:scores}
\end{figure}

Cluster-scale systems (cCL and eCL combined) account for 600 of the 1,051 candidates (57.1\%), including 426 Grade~A and 174 Grade~B systems. The catalogue contains 451 galaxy-scale (42.9\%), 429 compact cluster-scale (40.8\%) and 171 extended cluster-scale (16.3\%) candidates. The fraction of candidates in Grade~A rises with lens scale, from 65.0\% for Ga to 68.5\% for cCL and 77.2\% for eCL (Fig.~\ref{fig:scores}a).

For the 1,049 candidates with traced arcs, the median arc radius is $3.77\asec$, with 16th and 84th percentiles of $2.22\asec$ and $7.37\asec$. The median radii are $2.49\asec$, $4.79\asec$ and $9.63\asec$ for Ga, cCL and eCL systems, respectively (Fig.~\ref{fig:scores}b). The distributions overlap near both reference radii because the classification also takes account of the arc geometry and the surrounding galaxies.

The 451 galaxy-scale candidates are not predominantly isolated field-galaxy lenses; rather, they are placed in this class because their lensing morphology appears to be governed by a single deflector galaxy. Visual and catalogue inspection shows that almost all of these systems still reside in cluster environments: most consist of clean, compact arcs formed around a BCG, most of the remainder are galaxies situated within cluster environments, and only a small number are isolated field galaxies. We therefore refrain from quantitatively subdividing the galaxy-scale sample by environment. The bottom two rows of Fig.~\ref{fig:gallery} show 12 representative Grade~A galaxy-scale systems.

\subsection{Redshift and richness distributions}
\label{sec:physical_trends}

\begin{figure}
\centering
\includegraphics[width=\columnwidth]{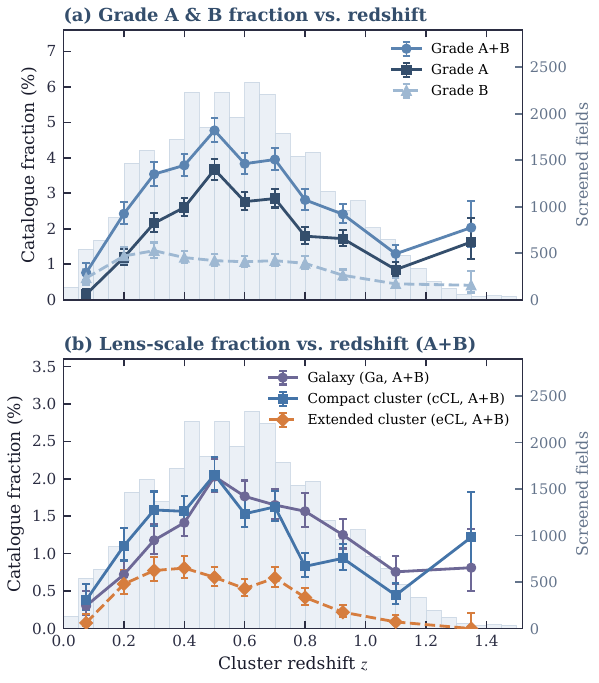}
\caption{Fraction of screened fields containing a catalogue candidate as a function of cluster redshift. The plotted range $0<z\leq 1.5$ includes 32,044 fields and 1,044 candidates. Panel (a) shows Grades~A and B separately and combined. Panel (b) divides the combined sample by primary lens scale. Candidate fractions are evaluated in redshift bins of width $\Delta z=0.10$ across $0.15\leq z<0.85$, widened at the low- and high-redshift ends ($[0,0.15)$, $[0.85,1.0)$, $[1.0,1.2)$ and $[1.2,1.5]$) to preserve bin counts; shaded histograms show the number of screened fields per $\Delta z=0.05$ bin (right axes). Error bars show 68\% Wilson confidence intervals reflecting the finite number of fields in each bin.}
\label{fig:redshift}
\end{figure}

\begin{figure}
\centering
\includegraphics[width=\columnwidth]{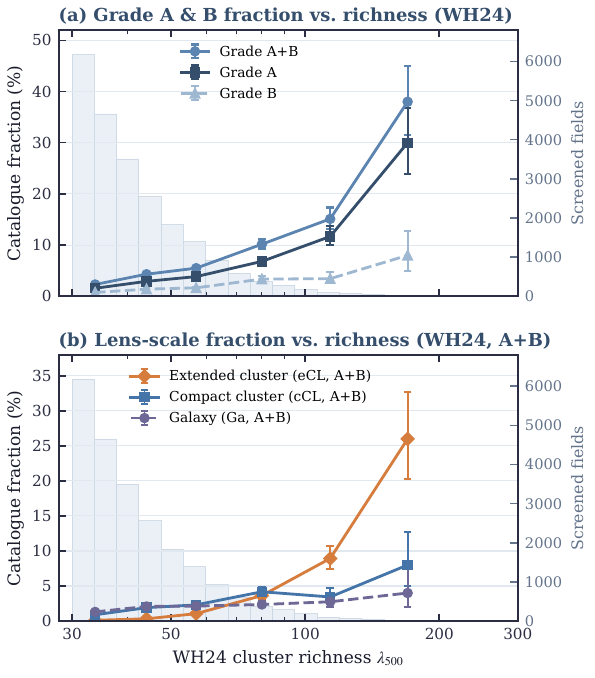}
\caption{Strong-lens candidate fractions as a function of cluster richness $\lrich$ for the 22,720 screened WH24 fields. Panel (a) shows Grades~A and B separately and combined. Panel (b) splits the combined sample by primary lens scale. Points show the fraction of screened WH24 fields containing a candidate in six richness bins ($[30,40)$, $[40,50)$, $[50,70)$, $[70,100)$, $[100,150)$ and $\lrich\geq 150$), plotted at each bin median with 68\% Wilson confidence intervals. Shaded histograms show the number of screened WH24 fields in bins of width $\Delta\log_{10}\lrich=0.05$ (right axes).}
\label{fig:richness}
\end{figure}

We use the redshift and optical richness of the parent cluster to characterise each candidate field. In Figs~\ref{fig:redshift} and~\ref{fig:richness}, the shaded histograms show the distribution of all screened fields, and the curves show the fraction of fields in each bin that host a Grade~A or Grade~B candidate.

The 1,046 candidates with parent redshifts concentrate around a median of $z=0.55$, with just over half in $0.4\leq z<0.7$---matching the peak of the screened-field distribution (Fig.~\ref{fig:redshift}a). The combined candidate fraction peaks at 4.8\% near $z=0.5$ (more sharply for Grade~A than Grade~B) and declines towards $z\gtrsim 1$, where the small number of screened fields leads to wide confidence intervals. Across lens scales, the distributions overlap substantially, with galaxy-scale and compact cluster-scale systems dominating the centre and the sparse $z\geq 1$ tail (Fig.~\ref{fig:redshift}b). Extended cluster-scale candidates lie at a slightly lower median redshift ($z=0.51$, versus $0.54$ for cCL and $0.59$ for Ga) and peak earlier in fraction ($0.25\leq z<0.45$), consistent with both the fixed angular scale guide ($r_{\mathrm{arc}}\geq 8\asec$) and the higher share of very rich clusters at lower redshift.

Restricting the richness comparison to the 22,720 WH24 fields (879 candidates) ensures a uniform definition of $\lrich$. Both grades share a combined median of $\lrich=46$, with more than half of the candidates---and most screened fields---at $\lrich<50$ (Fig.~\ref{fig:richness}a). While screened field counts drop steeply at higher richness, the observed Grade~A+B fraction rises from 2.3\% at $30\leq\lrich<40$ to 38\% in the richest bin ($\lrich\geq 150$, 50 fields), where the small sample size yields wide confidence intervals. This contrast is driven mainly by extended cluster-scale lenses (Fig.~\ref{fig:richness}b): their distribution is broader and centred at higher richness (median $\lrich\approx 75$, versus $45$ for cCL and $42$ for Ga), accounting for 62\% (39/63) of candidates at $\lrich\geq 100$ and rising to 26\% of screened fields at $\lrich\geq 150$, as expected for more massive clusters having larger strong-lensing cross-sections.

\section{Discussion}
\label{sec:discussion}

\subsection{Limitations of MLLM screening}
\label{sec:ambiguities}

\begin{figure}
\centering
\includegraphics[width=\columnwidth]{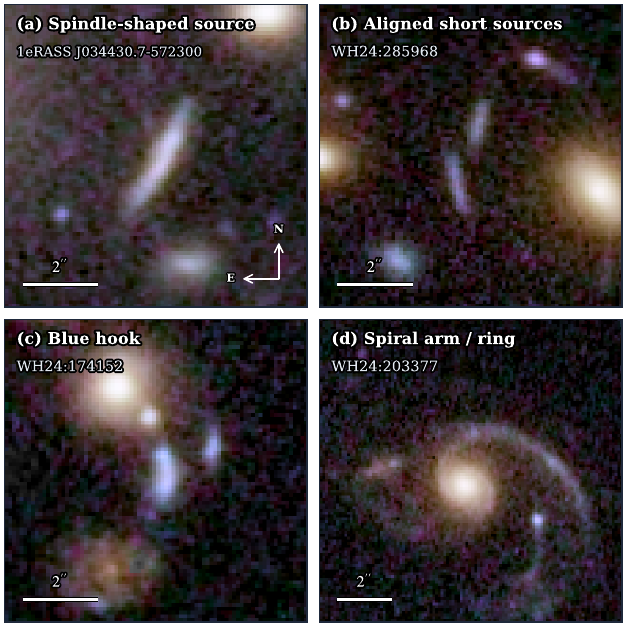}
\caption{Four fields retained after both MLLM screening stages and subsequently classified as Grade~C non-lenses by the experts. The examples illustrate (a) an elongated edge-on galaxy, (b) a chance alignment of two short, elongated sources, (c) a blue hook near a bright galaxy and (d) a spiral arm or ring-like feature. These descriptions reflect our interpretation of the images. Scale bars span $2\asec$; north is up and east is left.}
\label{fig:ambiguities}
\end{figure}

Some features that passed both stages of MLLM screening also admit plausible non-lensing explanations (Fig.~\ref{fig:ambiguities}). A slightly curved, elongated edge-on galaxy can resemble a lensed arc, particularly when its central bulge is difficult to discern. A chance alignment of two short, elongated sources can mimic a segmented arc. A faint blue hook projected near a bright galaxy can suggest a tangential arc, while a spiral arm or an outer ring can mimic a partial Einstein ring.

Beyond residual false positives, the MLLM screening design imposes several observational and methodological limitations. In Stage~1, GPT-6.2-Sol inspects a single full-field composite at a fixed dynamic range without interactive zoom-in or re-stretching; compact, low-surface-brightness or crowded-core arcs can therefore receive modest scores below the $S = 80$ selection cut and never reach the agent team (quantified against \Euclid{} Q1 in Section~\ref{sec:complementarity}). Performance also depends noticeably on colour information: VIS-only fields yield both a lower overall candidate fraction and a lower Grade~A share (25 of 1,116, or 2.2\%, with 52.0\% Grade~A) than $\HE/\YE/\mathrm{VIS}$ colour cutouts (1,026 of 31,985, or 3.2\%, with 68.8\% Grade~A), showing that multi-band colour contrast remains important for separating blue lensed arcs from red cluster members.

\subsection{Purity, completeness and comparison with \Euclid{} Q1}
\label{sec:complementarity}

Despite the morphological ambiguities discussed in Section~\ref{sec:ambiguities}, the two-stage pipeline achieves high purity while eliminating roughly 96\% of the visual inspection workload. Expert review confirms 78.7\% (1,051 of 1,335) of the reviewed fields in the analysis as Grade~A or Grade~B candidates, demonstrating the effectiveness of agent-based local zoom-in reassessment for rejecting common morphological impostors.

To evaluate completeness against an external visual benchmark, we compared our DR1 catalogue with the \Euclid{} Q1 strong-lensing cluster sample of \citet{bergamini}, using sky positions and image morphology to identify counterparts. Unlike our pipeline, the Q1 search applied no automated pre-selection and instead visually inspected every cluster in its parent catalogue, making it a well-suited benchmark for validating our completeness. Among the 83 published Q1 strong-lensing clusters ($\mathcal{P}_{\mathrm{lens}} > 0.5$), 79 are covered by our screened DR1 fields; we grouped these 79 systems into three tiers based on their Q1 lensing probability $\mathcal{P}_{\mathrm{lens}}$:
\begin{itemize}[leftmargin=1.2em,itemsep=3pt,topsep=3pt]
\item \textit{$\mathcal{P}_{\mathrm{lens}} = 1$.} We recover 14/14 secure clusters as Grade~A, including the 13 systems from the main visual-inspection phase and the calibration cluster RMJ035250.8$-$492809.2 of \citet{bergamini}. For the latter, the multiple bright nuclei and the two arcs in the Q1 image match the system in our DR1 cutout. Among the 14 recovered $\mathcal{P}_{\mathrm{lens}} = 1$ fields, the primary candidate is classified as extended cluster-scale in six, compact cluster-scale in two and galaxy-scale in six, where compact arcs ($r_{\mathrm{arc}} \approx 1.9\asec$--$3.3\asec$) lie tightly around a single dominant BCG.
\item \textit{$0.8 \leq \mathcal{P}_{\mathrm{lens}} < 1$.} Stage~1 screening ($S \geq 80$) selects 16/17 (94.1\%) screened fields, and 12/17 (70.6\%) are retained by the agent team and confirmed in our final catalogue (10 Grade~A, 2 Grade~B and no Grade~C). Combining both high-confidence tiers ($\mathcal{P}_{\mathrm{lens}} \geq 0.8$, matching our Grade~A threshold), 30/31 (96.8\%) pass Stage~1 and 26/31 (83.9\%) enter the final catalogue (24 Grade~A and 2 Grade~B).
\item \textit{$0.5 < \mathcal{P}_{\mathrm{lens}} < 0.8$.} Stage~1 screening selects 20/48 (41.7\%) screened fields; all 20 are retained by the agent team, and 19/48 (39.6\%) enter our final catalogue (8 Grade~A and 11 Grade~B, with the remaining one classified as Grade~C). Across all 79 screened Q1 clusters with $\mathcal{P}_{\mathrm{lens}} > 0.5$, our pipeline recovers 45/79 (57.0\%: 32 Grade~A and 13 Grade~B), while four of the 83 published Q1 clusters are excluded before screening by parent-catalogue boundaries and centring offsets.
\end{itemize}

Overall, 34 of the 79 screened Q1 clusters are not recovered in our final catalogue, and this loss occurs predominantly at the single-view Stage~1 cut ($S \geq 80$) rather than in subsequent stages. Specifically, 29 Q1 fields score below $S = 80$, and almost all of them (28/29) belong to the moderate-confidence tier ($0.5 < \mathcal{P}_{\mathrm{lens}} < 0.8$) with fainter or less unambiguous arcs. By contrast, attrition after Stage~1 is small: of the 50 Q1 fields passing $S \geq 80$, only four are rejected during agent-based morphological reassessment and one receives Grade~C from the experts. The lower recall at low $\mathcal{P}_{\mathrm{lens}}$ is expected, as our pipeline is explicitly designed to filter out large numbers of low-confidence candidates to keep the human visual inspection workload manageable. This trade-off also aligns with our primary goal of assembling a sample for strong-lensing modelling: low-confidence candidates typically lack prominent arcs or clear multiple images and are therefore difficult to use directly for lens modelling. Together with the high recovery of $\mathcal{P}_{\mathrm{lens}} \geq 0.8$ clusters above, these results indicate that our catalogue is relatively complete for prominent, high-confidence systems in DR1, providing a gold sample for high-precision strong-lensing modelling.

\section{Conclusions}
\label{sec:conclusions}

To assemble a large, space-resolved sample suited for high-precision strong-lensing modelling, we conducted a systematic, multi-scale search across 33,101 galaxy cluster fields compiled from 23 public catalogues in \Euclid{} DR1-Foundation imaging (31,985 $\HE/\YE/\mathrm{VIS}$ colour and 1,116 VIS-only cutouts). By pairing direct MLLM screening (GPT-6.2-Sol) with autonomous multi-agent morphological reassessment (GPT-6.2-Astra), we reduced the human visual inspection workload by approximately 96\%, leaving 1,335 fields for independent grading by six strong-lensing experts. Our main conclusions are as follows:
\begin{enumerate}[leftmargin=1.4em,itemsep=2pt,topsep=3pt]
\item \textit{A large, multi-scale strong-lens gold sample in \Euclid{} DR1.} Expert visual classification confirms 1,051 strong-lens candidates (719 Grade~A and 332 Grade~B), comprising 171 extended cluster-scale, 429 compact cluster-scale and 451 galaxy-scale systems (with the galaxy-scale lenses predominantly associated with cluster member galaxies). Of these 1,051 systems, 586 (55.8\%) are potentially newly identified in \Euclid{} imaging, 445 (42.3\%) have no secure counterpart in the catalogues and literature examined, and 1,000 (95.1\%) lack archival HST or JWST coverage of their lensing configurations---substantially expanding the census of space-resolved cluster-field lenses available for detailed mass modelling.
\item \textit{High purity and high completeness for lenses suitable for mass modelling.} The two-stage pipeline achieves an expert-confirmed purity of 78.7\% (1,051/1,335). Validated against the fully visually inspected \Euclid{} Q1 strong-lensing cluster sample, we recover 14/14 secure clusters ($\mathcal{P}_{\mathrm{lens}}=1$, all Grade~A) and 83.9\% (26/31, including 24 Grade~A) of high-confidence clusters ($\mathcal{P}_{\mathrm{lens}} \geq 0.8$). By intentionally filtering out low-confidence candidates---which typically lack prominent arcs or clear multiple images and are difficult to use directly for lens modelling---our pipeline achieves high completeness specifically for the prominent, high-confidence systems that form a gold sample for strong-lensing modelling.
\item \textit{A scalable, training-free workflow for wide-field strong-lens discovery.} Without assembling a dedicated labelled training set or fine-tuning task-specific models, general-purpose MLLMs combined with autonomous multi-agent reassessment effectively separate genuine lensing morphologies from common impostors across tens of thousands of crowded cluster cores. This workflow provides a practical, reproducible framework for scaling strong-lens searches to future \Euclid{} data releases and the full Euclid Wide Survey.
\item \textit{A reliable real-data sample for future machine-learning lens searches.} Built directly from \Euclid{} DR1 imaging with expert visual grades, our catalogue provides a large, reliable training and validation sample for supervised machine-learning strong-lens searches in galaxy clusters, helping to bridge the gap between simulated training sets and real space-based observations.
\end{enumerate}

Together, this DR1 gold sample provides an immediate resource for spectroscopic follow-up, high-precision mass modelling of galaxy clusters---constraining inner dark-matter halo profiles and subhalo populations---and studies of gravitationally magnified high-redshift galaxies.

\section*{Acknowledgements}

We acknowledge support from the National Natural Science Foundation of China (grant No.~12588202), the China Manned Space Program (grant Nos.~\mbox{CMS-CSST-2025-A03} and \mbox{CMS-CSST-2025-A20}), and the CAS Project for Young Scientists in Basic Research (grant No.~YSBR-062).

This work has made use of data from the \Euclid{} mission of the European Space Agency (ESA) and the \Euclid{} Consortium. We acknowledge the teams that produced the public cluster catalogues listed in Table~\ref{tab:parent_catalogues}.

\section*{Data Availability}

The catalogue of 1,051 Grade~A and B strong-lens candidates is publicly available at \url{https://github.com/xianghao-ma/Euclid-DR1-Cluster-Strong-Lenses-Data}. We provide four CSV tables containing the candidate catalogue, initial scores and selection status for all 33,101 screened fields, coordinates of traced arcs and candidate multiple images, and literature cross-matches, together with \texttt{prompts.json}, which records the MLLM prompts and inference settings for cutout selection, initial screening and multi-agent reassessment. The release excludes the image cutouts. Appendix~\ref{sec:format} describes the release files. Appendices~\ref{sec:parent_tables} and~\ref{sec:lens_matches} list the parent cluster catalogues and previous lens searches, respectively.

\bibliographystyle{mnras}
\bibliography{references}

\appendix
\section{Machine-readable catalogue schema and search prompts}
\label{sec:format}

The release comprises four UTF-8 CSV tables and \texttt{prompts.json}. The identifier \texttt{field\_id} links each candidate to the cutout in which it was selected. The identifier \texttt{lens\_id} links each primary candidate to its annotations and literature matches. All sky coordinates are in ICRS degrees and angular separations are in arcseconds. Empty cells indicate missing or inapplicable values.

\medskip
\noindent\textit{Screened fields.}
\texttt{parent\_sample.csv} contains one row per screened cutout. Each row identifies the parent catalogue entry and gives the cutout centre, dimensions, imaging bands, initial score $S$ and number of proposed features. For $S\geq80$, \texttt{position\_group\_id} identifies the group obtained by linking proposals in different cutouts within $1\asec$ of each other. The redshift and richness refer to the parent catalogue entry. The primary deflector may lie at a different redshift. Richness definitions vary across catalogues, so we use only WH24 $\lrich$ in Section~\ref{sec:physical_trends}.

The column \texttt{selection\_status} records the outcome for each cutout. We label 29,446 cutouts with $S<80$ as \texttt{below\_threshold} and 160 additional views of retained fields as \texttt{duplicate}. The 2,160 cutouts labelled \texttt{not\_retained} underwent morphological screening but fall outside the final analysis.

The remaining 1,335 rows give the expert grades of the representative fields in the analysis. Only the 719 Grade~A and 332 Grade~B fields carry a \texttt{lens\_id}. The 284 Grade~C fields have $\mathcal{P}_{\mathrm{lens}}<0.5$.

\medskip
\noindent\textit{Primary candidates.}
\texttt{candidates\_AB.csv} lists one primary system per Grade~A or B field. Each row gives the six experts' vote counts, the resulting $\mathcal{P}_{\mathrm{lens}}$ and grade (Section~\ref{sec:expert_inspection}), the adopted deflector position, the apparent lens scale (\texttt{Ga}, \texttt{cCL} or \texttt{eCL}) and the characteristic arc radius $r_{\mathrm{arc}}$ (Section~\ref{sec:lens_scale}). We report $r_{\mathrm{arc}}$ as a geometric measure of the image configuration and do not infer Einstein radii.

\medskip
\noindent\textit{Arcs and multiple images.}
\texttt{regions.csv} contains 2,593 arc traces and 306 candidate image positions. The flag \texttt{credible} indicates whether the agents classified the feature as credible (1) or pending (0), whereas the expert grade applies to the field. The columns \texttt{points} and \texttt{sky\_points} store the pixel and sky coordinates as JSON arrays. Pixel coordinates refer to the original cutout, with north up and east to the left. The upper-left pixel is centred at $(0.5,0.5)$, with $x$ increasing to the right and $y$ downwards at $0.1\asec$ per pixel. The flag \texttt{is\_primary} identifies features assigned to the primary system.

To reproduce $r_{\mathrm{arc}}$, select rows with \texttt{used\_for\_radius=1} and take the median of \texttt{r\_arc\_arcsec} for each \texttt{lens\_id}. Each arc contributes one value, the median angular separation of the vertices of its main trace from the adopted deflector centre. The 1,163 selected arcs yield radii for 1,049 systems.

\medskip
\noindent\textit{Previous reports and archival imaging.}
\texttt{literature\_matches.csv} lists the sources and identifiers of accepted matches for each candidate (Appendix~\ref{sec:lens_matches}). The flags \texttt{known\_euclid} and \texttt{known\_non\_euclid} indicate matches in other \Euclid{} searches and in non-\Euclid{} studies, respectively. When both flags are zero, \texttt{match\_status} distinguishes ambiguous associations (89 systems) from cases with no nearby catalogue entry (356 systems). Of the 45 fields with a \texttt{Q1\_cluster\_id}, 37 have a primary lens that we matched to a system in the Q1 cluster catalogue. The other eight are field associations only. The HST and JWST coverage flags indicate whether an archival image footprint contains the adopted lens centre and all vertices assigned to the primary system.

\medskip
\noindent\textit{MLLM prompts.}
\texttt{prompts.json} stores the three prompt records used in this work under the \texttt{prompts} object: \texttt{cutout\_selection} (Section~\ref{sec:display}), \texttt{initial\_screening} (Section~\ref{sec:initial_screening}) and \texttt{agent\_team\_example} (condensed instructions for Section~\ref{sec:agent_review}). Each record specifies the model, inference settings and prompt text.

\onecolumn
\section{Parent cluster catalogues and Grade~A/B candidates}
\label{sec:parent_tables}

\begingroup
\makeatletter
\def\fps@table{!ht}
\makeatother
\begin{table*}
\centering
\caption{Parent galaxy-cluster catalogues contributing to the \Euclid{} DR1-Foundation search inventory and their Grade~A and Grade~B strong-lens counts and fractions. ``In DR1 MER'' gives the number of native catalogue entries inside the adopted \Euclid{} DR1 merged-catalogue footprints. ``Parent'' counts selected centres by representative catalogue. ``Screened'' counts fields with usable imaging submitted to GPT-6.2-Sol. Columns A, B, A+B (\%) and eCL report the counts of Grade~A, Grade~B, combined A+B candidates (percentage of screened fields) and extended cluster-scale (eCL) A+B systems attributed to each parent catalogue.}
\label{tab:parent_catalogues}
\footnotesize
\setlength{\tabcolsep}{2.6pt}
\begin{tabular}{llrrrrrrrr}
\toprule
Catalogue & Selection & Reference & In DR1 MER & Parent & Screened & A & B & A+B (\%) & eCL \\
\midrule
WH24 ($\lambda_{500}>30$) & Optical & \citet{wh24} & 200,992 & 25,039 & 22,720 & 605 & 274 & 879 (3.9\%) & 146 \\
Yang DESI DR8 & Optical & \citet{yang2021} & 6,559 & 3,792 & 3,191 & 23 & 17 & 40 (1.3\%) & 5 \\
eRASS1 primary v3.2 & X-ray & \citet{bulbul2024} & 3,038 & 1,454 & 1,327 & 6 & 6 & 12 (0.9\%) & 1 \\
redMaPPer DES Y3 & Optical & \citet{abbott2025} & 7,237 & 1,371 & 1,273 & 30 & 8 & 38 (3.0\%) & 7 \\
SPT-3G 5-yr & SZ & \citet{bleem2026} & 2,365 & 1,170 & 1,029 & 12 & 6 & 18 (1.7\%) & 4 \\
WHL15 (updated) & Optical & \citet{wen2015} & 2,465 & 850 & 698 & 3 & 1 & 4 (0.6\%) & 0 \\
redMaPPer DES Y1 & Optical & \citet{mcclintock2019} & 3,536 & 576 & 539 & 11 & 6 & 17 (3.2\%) & 3 \\
ACT DR5--MCMF & SZ/Opt. & \citet{klein2024} & 783 & 310 & 284 & 2 & 0 & 2 (0.7\%) & 1 \\
ACT DR6 v1.0 & SZ & \citet{aguena2026} & 1,443 & 304 & 271 & 11 & 4 & 15 (5.5\%) & 1 \\
RASS--MCMF & X-ray/Opt. & \citet{klein2023} & 1,014 & 283 & 245 & 5 & 1 & 6 (2.4\%) & 2 \\
Abell supplement & Optical & \citet{abell1989} & 316 & 232 & 217 & 0 & 2 & 2 (0.9\%) & 0 \\
MARD-Y3 & X-ray/Opt. & \citet{klein2019} & 1,111 & 226 & 213 & 3 & 3 & 6 (2.8\%) & 0 \\
Abell south & Optical & \citet{abell1989} & 336 & 234 & 210 & 0 & 0 & 0 (0.0\%) & 0 \\
ComPRASS & X-ray/SZ & \citet{tarrio2019} & 229 & 153 & 142 & 2 & 0 & 2 (1.4\%) & 0 \\
redMaPPer DES SV & Optical & \citet{rykoff2016} & 654 & 142 & 132 & 1 & 1 & 2 (1.5\%) & 0 \\
MCXC-II & X-ray & \citet{sadibekova2024} & 275 & 146 & 131 & 1 & 0 & 1 (0.8\%) & 0 \\
Abell north & Optical & \citet{abell1989} & 145 & 137 & 117 & 0 & 1 & 1 (0.9\%) & 0 \\
SPT-SZ--MCMF & SZ/Opt. & \citet{klein2024b} & 383 & 79 & 75 & 1 & 1 & 2 (2.7\%) & 1 \\
PSZ--SPT & SZ & \citet{melin2021} & 202 & 79 & 73 & 0 & 0 & 0 (0.0\%) & 0 \\
redMaPPer SDSS DR8 & Optical & \citet{rykoff2014} & 322 & 80 & 70 & 2 & 1 & 3 (4.3\%) & 0 \\
WHL15 (new) & Optical & \citet{wen2015} & 289 & 79 & 66 & 1 & 0 & 1 (1.5\%) & 0 \\
X-CLASS & X-ray & \citet{moysan2026} & 181 & 57 & 52 & 0 & 0 & 0 (0.0\%) & 0 \\
MCCD v1.2 & Multi-band & \citet{melin2026} & 76 & 28 & 26 & 0 & 0 & 0 (0.0\%) & 0 \\
\midrule
\textbf{Total (23 catalogues)} & --- & --- & \textbf{233,951} & \textbf{36,821} & \textbf{33,101} & \textbf{719} & \textbf{332} & \textbf{1,051 (3.2\%)} & \textbf{171} \\
\bottomrule
\end{tabular}
\end{table*}

\endgroup

\clearpage
\section{Cross-matches with previous lens searches}
\label{sec:lens_matches}

\begingroup
\makeatletter
\def\fps@table{!ht}
\makeatother
\begin{table}
\centering
\caption{Sources of previous lens reports for the 1,051 Grade~A and B candidates. The first row gives the Q1 cluster fields recovered in Section~\ref{sec:complementarity}. The indented row gives the subset with a primary lens match. All other rows count distinct primary systems. Grades and lens scales refer to our classifications.}
\label{tab:lens_matches}
\small
\setlength{\tabcolsep}{6pt}
\begin{tabular*}{\textwidth}{@{\extracolsep{\fill}}llrrrrrr@{}}
\toprule
Source & Reference or data release & Total & A & B & eCL & cCL & Ga \\
\midrule
\multicolumn{8}{@{}l}{\textit{Other \Euclid{} lens searches}} \\[2pt]
Q1 cluster fields & \href{https://doi.org/10.1051/0004-6361/202554577}{Bergamini et al. (2026)} & 45 & 32 & 13 & 10 & 13 & 22 \\
\quad\textit{Primary lens matches (subset)} & & 37 & 29 & 8 & 10 & 12 & 15 \\
Q1 giant arcs & \href{https://arxiv.org/abs/2511.03064}{Bazzanini et al. (2026)} & 19 & 18 & 1 & 5 & 5 & 9 \\
Q1 Strong Lensing Discovery Engine (SLDE) & \href{https://zenodo.org/records/15025832}{Zenodo 15025832} & 25 & 17 & 8 & 0 & 7 & 18 \\
Q1 SLDE F (bright and low-redshift lenses) & \href{https://zenodo.org/records/19260200}{Zenodo 19260200} & 2 & 1 & 1 & 0 & 0 & 2 \\
Q1 AgileLens & \href{https://arxiv.org/abs/2604.06648}{arXiv:2604.06648} & 10 & 8 & 2 & 0 & 0 & 10 \\
Q1 SLDE missed targets & \href{https://zenodo.org/records/17425610}{Zenodo 17425610} & 1 & 1 & 0 & 0 & 0 & 1 \\
DR1 ECLIPSE (grades A, B and C) & \href{https://zenodo.org/records/19654904}{Zenodo 19654904} & 396 & 330 & 66 & 6 & 131 & 259 \\
DR1 dark-source search & \href{https://arxiv.org/abs/2612.10219}{Li et al. (2026)} & 27 & 23 & 4 & 0 & 11 & 16 \\
Early Release Observations & \href{https://arxiv.org/abs/2502.09802}{arXiv:2502.09802} & 2 & 2 & 0 & 0 & 1 & 1 \\
Galaxy Zoo outside Q1 & \href{https://zenodo.org/records/15025832}{Zenodo 15025832} & 7 & 7 & 0 & 1 & 4 & 2 \\
\midrule
\multicolumn{8}{@{}l}{\textit{Non-\Euclid{} reports and compilations}} \\[2pt]
Lenscat & \href{https://github.com/lenscat/lenscat}{Lenscat catalogue} & 218 & 182 & 36 & 51 & 114 & 53 \\
DES bright arcs & \href{https://doi.org/10.3847/1538-4365/aa8667}{Diehl et al. (2017)} & 77 & 62 & 15 & 28 & 38 & 11 \\
DES Bright Arcs Survey & \href{https://arxiv.org/abs/2110.02418}{O'Donnell et al. (2022)} & 41 & 40 & 1 & 15 & 24 & 2 \\
DES high-redshift sample & \href{https://cdsarc.cds.unistra.fr/viz-bin/cat/J/MNRAS/484/5330}{Jacobs et al. (2019), MNRAS} & 3 & 3 & 0 & 0 & 1 & 2 \\
DES lens candidates (tables 1 and 5) & \href{https://doi.org/10.3847/1538-4365/ab26b6}{Jacobs et al. (2019), ApJS} & 88 & 75 & 13 & 12 & 48 & 28 \\
Space Warps DES & \href{https://doi.org/10.3847/1538-4357/ae450c}{DES Y6} & 66 & 57 & 9 & 2 & 39 & 25 \\
DESI Legacy Imaging Surveys cluster lenses & \href{https://arxiv.org/abs/2601.11054}{Zhang et al. (2026)} & 29 & 22 & 7 & 18 & 11 & 0 \\
DESI Legacy Imaging Surveys DR10 & \href{https://arxiv.org/abs/2508.20087}{Inchausti et al. (2025)} & 17 & 17 & 0 & 1 & 9 & 7 \\
GLUE & \href{https://zenodo.org/records/15355369}{Zenodo 15355369} & 7 & 6 & 1 & 0 & 2 & 5 \\
COOL-LAMPS & \href{https://arxiv.org/abs/2401.08575}{arXiv:2401.08575} & 6 & 6 & 0 & 2 & 4 & 0 \\
SuGOHI-c & \href{https://arxiv.org/abs/2002.01611}{Jaelani et al. (2020)} & 3 & 3 & 0 & 1 & 0 & 2 \\
Spectroscopic arcs & \href{https://cdsarc.cds.unistra.fr/viz-bin/cat/J/ApJS/227/3}{Bayliss et al. (2016)} & 2 & 2 & 0 & 2 & 0 & 0 \\
Cluster lens catalogue & \href{https://cdsarc.cds.unistra.fr/viz-bin/cat/J/ApJ/928/87}{Fox et al. (2022)} & 1 & 1 & 0 & 1 & 0 & 0 \\
Earlier reports cited by ECLIPSE & \href{https://zenodo.org/records/19654904}{ECLIPSE cross-references} & 122 & 116 & 6 & 2 & 63 & 57 \\
Individual cluster reports & See notes below & 5 & 4 & 1 & 5 & 0 & 0 \\
\midrule
\multicolumn{8}{@{}l}{\textit{Distinct systems across sources}} \\[2pt]
Any other \Euclid{} search &  & 465 & 385 & 80 & 16 & 155 & 294 \\
Any non-\Euclid{} report &  & 277 & 232 & 45 & 66 & 135 & 76 \\
Reported in both sets &  & 136 & 129 & 7 & 7 & 68 & 61 \\
\textbf{All previously reported systems} &  & \textbf{606} & \textbf{488} & \textbf{118} & \textbf{75} & \textbf{222} & \textbf{309} \\
No secure counterpart &  & 445 & 231 & 214 & 96 & 207 & 142 \\
\textbf{Full candidate sample} &  & \textbf{1,051} & \textbf{719} & \textbf{332} & \textbf{171} & \textbf{429} & \textbf{451} \\
\bottomrule
\end{tabular*}
\par\smallskip
\raggedright
\textit{Q1 matching criteria.}
We recovered 45 of the 79 Q1 cluster fields in our comparison sample, including 26 of the 31 with Q1 $\mathcal{P}_{\mathrm{lens}}\geq0.8$. In 43 fields the Q1 cluster position lies within $30\asec$ of our parent cluster centre, and we included the remaining two at larger offsets where the arcs agree with the published images. We accepted a primary lens match in 30 fields where the Q1 cluster position lies within $2\asec$ of our adopted deflector centre and in seven further fields where the arc configuration agrees with fig.~A.1 of Bazzanini et al. (2026). Only these 37 systems enter the totals as Bergamini et al. (2026) matches. For the remaining eight fields, the published Q1 cluster catalogue gives only the cluster coordinates, and the publications we examined contain no images identifying the specific lensing features marked by the Q1 cluster inspectors. We therefore cannot establish whether both searches identified the same lensing features. Two of these fields enter the totals through independent matches in Q1 AgileLens and SLDE.
\end{table}

\endgroup

\noindent\textit{Matching criteria.}
We searched within $60\asec$ of both the adopted lens centre and the parent cluster centre, extending the search radius to $90\asec$ for Lenscat, \citet{zhang2026} and the Q1 cluster catalogue. We generally required a lens-centre separation of at most $2\asec$. We also accepted published arc positions within $1.5\asec$ of a traced arc if the corresponding deflector lay within $5\asec$ of our lens centre or the arc had a spectroscopic identification. For Q1 cluster lenses we additionally checked published images. A match to a lens system does not establish the identity of the background source.

\medskip
\noindent\textit{Counting conventions.}
We counted each primary system once per source, combining lens and arc records. Sources overlap, including compilations and the original searches they cite. The 136 systems common to both sets enter the total of 606 only once. Of the 445 candidates without a secure match, 356 have no catalogue counterpart within the search windows and 89 have only ambiguous associations. We assessed HST and JWST imaging coverage separately.

\medskip
\noindent\textit{Individual cluster reports.}
We also checked \href{https://arxiv.org/abs/astro-ph/9506145}{Abell~2280}, \href{https://arxiv.org/abs/2010.00027}{MACS~J0416.1$-$2403}, \href{https://relics.stsci.edu/clusters.html}{Abell~3192}, \href{https://arxiv.org/abs/2507.08949}{SPT-CL~J0546$-$5345} and \href{https://arxiv.org/abs/1409.0850}{SPT-CL~J0403$-$5719} against the literature.

\bsp	
\label{lastpage}
\end{document}